\documentclass[conference]{IEEEtran}
\IEEEoverridecommandlockouts
\usepackage{cite}
\usepackage{amsmath,amssymb,amsfonts}
\usepackage{algorithmic}
\usepackage{graphicx}
\usepackage{textcomp}
\usepackage{xcolor}
\usepackage{tikz-cd}
\usepackage[capitalise,noabbrev]{cleveref}
\usepackage{mathtools}
\usepackage{subcaption}
\usepackage{booktabs}

\newcommand{\rcurs}{%
  \mathord{\text{\resizebox{.09in}{.08in}{%
    \includegraphics[trim=1em 0 14em 0,clip]{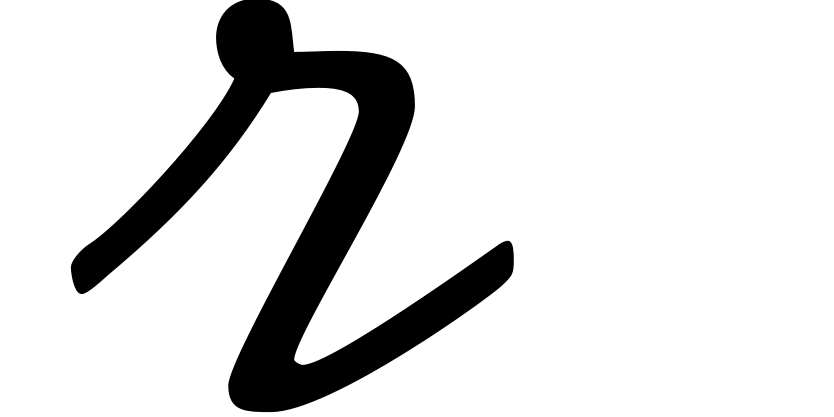}}}}}

\newcommand{\brcurs}{%
  \mathord{\text{\resizebox{.09in}{.08in}{%
    \includegraphics[trim=1em 0 14em 0,clip]{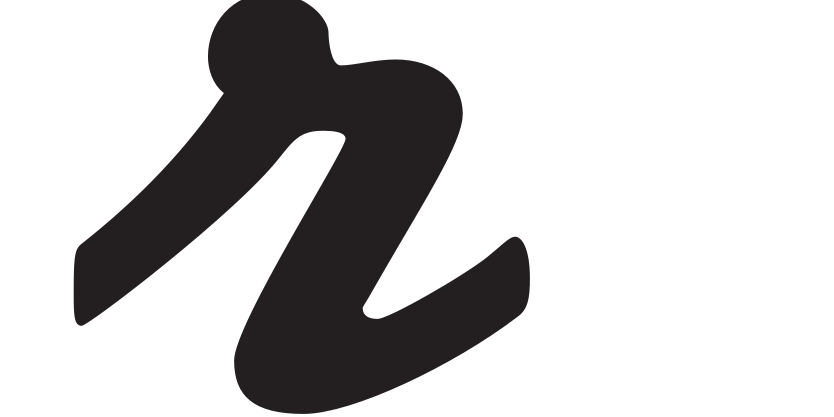}}}}}

\newcommand{\iid}{\stackrel{\mathrm{i.i.d.}}{\sim}}
\newcommand{\V}[1]{\boldsymbol{\mathbf{#1}}}
\newcommand{\given}{\,\vert\,}

\begin{document}

\title{Bayesian Learning of Graph-Based Interaction Potentials with Applications to Studying Animal Behavior}

\author{Daniel Waxman\textsuperscript{1,2}, Matthew Levine\textsuperscript{1}, Kurt Butler\textsuperscript{3}, \\Petar M. Djuri\'c\textsuperscript{4}, Emily Mackevicius\textsuperscript{1}, Dmitry Batenkov\textsuperscript{1}
\\
\textsuperscript{1}Basis Research Institute \textsuperscript{2}Massachusetts Institute of Technology \\\textsuperscript{3}University of Edinburgh \textsuperscript{4}Stony Brook University
}

\maketitle

\begin{abstract}
Systems of interacting agents --- for example, populations of animals --- form a mathematically interesting class of dynamical systems with complex emergent behaviors. We consider the ``identification'' problem, where the underlying dynamics must be recovered from data. We take a graphical approach to this problem, viewing interactions as messages passed over a graph; furthermore, we treat this problem as a Bayesian inverse problem, where the graph structure and the functional form of the messages are jointly inferred. This results in a new graph signal processing (GSP) perspective on the interacting agents problem. We explore how to recover models present in the literature, introduce new models that arise naturally from the GSP framing, and train and evaluate these models on a mix of synthetic and real-world datasets.
\end{abstract}

\begin{IEEEkeywords}
Graph Learning, Dynamical Systems, Animal Behavior
\end{IEEEkeywords}

\section{Introduction} \label{sec:intro}
Systems of interacting agents are ubiquitous in the natural world. These systems, called \emph{interacting particle systems} (IPS), exhibit complex emergent behavior that is difficult to anticipate from the individual level. A fundamental open question is how to infer the latent underlying dynamical rules from partial observations of trajectory data. A standard modeling paradigm for these interacting systems is given by Langevin-type stochastic differential equations \cite{romanczuk2012}, with terms contributed by the agent's environment and own motion, as well as its interaction with surrounding agents. In many practically relevant scenarios, the interaction term can be naturally expressed as message passing over a graph, where agents are nodes, and messages their interactions \cite{battaglia2016}. The corresponding graph structure --- and the functional form of the messages --- may have complex dependencies on various factors such as physical proximity of agents, their behavioral states, the environment, or a combination thereof.

We take a graph signal processing (GSP)-based view of this inference problem. GSP provides models over nodes whose connections and interactions are modeled by a graph \cite{djuric2018cooperative}; to take a common example, social media users may be nodes of the graph, and their friendships may be edges. Furthermore, these relationships and interactions may be asymmetric (for example, if users are allowed to unilaterally ``follow'' each other without reciprocation) \cite{marques2020signal}. The development of GSP follows by developing graphical analogues of many classical signal processing constructs, such as the graph signal and the graph Fourier transform, to model signals propagating across a network rather than over time.

The GSP-centric view we take in this work suggests a perspective that can help inject new ideas; to this end, we use several algorithms from statistical signal processing not typical of existing IPS inference work, and propose a new family of methods that includes higher-order (or ``multi-hop'') instantaneous graph interactions. We empirically show that the proposed model is able to recover complex graph topologies and force profiles. We further show that the model is capable of tracking real-world behavioral patterns, and that multi-hop graphical interactions improve tracking performance in this setting.

The rest of this work is organized as follows: in \cref{sec:problem_statement}, we explore background approaches and notation to be used in the subsequent sections. In \cref{sec:our_approach}, we introduce our Bayesian, graphical approach. In \cref{sec:experiments}, we illustrate our models on synthetic and real-world data, before offering some brief remarks and conclusions in \cref{sec:conclusions}.

\section{Background \& Notation} \label{sec:problem_statement}

Our approach is to model an IPS by means of graph signals. We thus briefly review \textit{(i)} IPS and their application to animal behavior, \textit{(ii)} the fundamentals of GSP, and \textit{(iii)} previous work, both in GSP system identification and IPS inference.

\subsection{Interacting Particle Systems}

An IPS describes the motion of $N$ particles $\V{x}^{(i)}(t) \in \mathbb{R}^{d_x}$ over time $t \in \mathbb{R}_{\geq 0}$, with $i = 1, \dots, N$ via a dynamical law. Let $\brcurs^{(i,j)}(t) \triangleq \V{x}^{(j)}(t) - \V{x}^{(i)}(t)$ denote the relative displacement between particles $i$ and $j$, and let $\rcurs^{(i,j)}(t) \triangleq \lVert \brcurs^{(i,j)}(t) \rVert_2$ denote their distance. A typical dynamical law (considered, e.g., in \cite{lu2022,lu2019nonparametric}) comprises an \emph{interaction kernel} $\phi \colon \mathbb{R}^+ \to \mathbb{R}$, which maps $\rcurs^{(i,j)}(t)$ to the strength of their interaction, resulting in a first-order stochastic differential equation
\begin{equation}
    \mathrm{d}\V{x}^{(i)}(t) = \frac{1}{N} \sum_{j \neq i}\phi(\rcurs^{(i,j)}(t)) \brcurs^{(i,j)}(t) \, \mathrm{d}t + \V{\Sigma} \, \mathrm{d}\V{B}^{(i)}(t),
\end{equation}
where $\V{\Sigma} \in \mathbb{R}^{d_x \times d_x}$ is a symmetric positive semidefinite matrix, and $\V{B}^{(i)}(t)$ are standard i.i.d. $d_x$-dimensional Brownian motions.

\subsection{Fundamentals of Graph Signal Processing}

Typical discrete-time signals $y[t]$ obtained by filtering $x[t]$ with a (causal) finite impulse response filter can be expressed in terms of the \emph{shift operator}  $z^{-1}(x)[t]=x[t-1]$:
\begin{equation*}
    y[t] = \sum_{k=0}^K a_k x[t-k]=\sum_{k=0}^K a_k z^{-k}(x)[t].
\end{equation*}

A \emph{graph signal} $\V{x} = \begin{bmatrix} x_1 \dots x_N \end{bmatrix}^\top \in \mathbb{R}^N$ assigns a value to each node of a graph $\mathcal{G} = (\mathcal{V}, \mathcal{E}, \V{W}).$ Here, $N$ is the number of nodes in $\mathcal{V}$. Filters on a graph signal follow from a \emph{graph shift operator (GSO)}, which is used similarly to the classical shift operator. Several choices of GSO are possible, but we follow the common use of the \emph{combinatorial graph Laplacian} (for undirected graphs) $\V{L} \triangleq \V{D} - \V{W}$, where $\V{D} = \operatorname{diag}(\V{W}\V{1})$. Taking an eigendecomposition $\V{L} = \V{U} \V{\Lambda} \V{U}^\top$, we obtain a \emph{graph Fourier transform} as $\hat{\V{x}} = \V{U}^\top \V{x}$, which is analogous to the classical Fourier transform \cite{mateos2019connecting}.

With this setup, we may define a \emph{graph-based filter} \cite{sandryhaila2013discrete}, a matrix-valued function operating on the spectrum of $\V{L}$. In particular, the graph-based filter is defined as $h(\V{L}) = \V{U} h(\V{\Lambda}) \V{U}^\top$, where $h(\lambda) = \sum_{k=0}^K h_k \lambda^k$ is its frequency response. It is then easy to verify that the filter may be equivalently represented in terms of its impulse response as
\begin{equation*}
    \V{y} = h(\V{L})\,\V{x} = \left(\sum_{k=0}^K h_k \V{L}^k\right) \V{x}.
\end{equation*}
In what follows, we will consider a graph signal dynamical law for interacting particles.

\subsection{Related Work}

Inference of IPS rules from trajectories has been studied using a variety of approaches. Nonparametric interaction kernel regression, in both first- and second-order  systems \cite{lu2019nonparametric, lu2022, miller2023a}, was combined with Gaussian process priors \cite{feng2024learning} and extended to heterogeneous systems \cite{lu2021a} and networks \cite{lang2026a}. While enjoying theoretical recovery guarantees \cite{li2021identifiability}, such approaches typically require exact state observations of multiple independent trajectory realizations. Related probabilistic approaches use latent Gaussian process ODEs to separate individual and interaction dynamics \cite{yildiz2022learning}, and Gaussian process SDEs to infer interpretable latent dynamics from noisy, unevenly sampled observations \cite{duncker2019learning}. 

Complementary work has used a variety of modeling approaches to infer effective interaction networks among groups of animals. Maximum-entropy approaches infer effective interactions from observed
correlations \cite{bialek2012statistical}, with dynamical extensions
capturing time-dependent alignment \cite{cavagna2014dynamical}. 
Statistical and mechanistic models can infer interaction rules, social structure, and latent behavioral states from animal movement and social behavior \cite{katz2011inferring,cavagna2014dynamical,scharf2016dynamic,milner2021modelling,bidari2022stochastic,calhoun2019unsupervised}.
 Neural-network-based methods such as relational inference and graph neural networks
\cite{kipf2018, graber2020, pan2024, ha2022, wu2025} largely focus on graph recovery or
trajectory prediction. Interpretable neural approaches infer interactions from animal
trajectories \cite{fujii2021learning, aitsahalia2025} and jointly recover interaction
functions and latent agent heterogeneity in simulated collective
systems \cite{allier2024decomposing}. Though work on recurrent neural networks shows that model mismatch can produce spurious inferred connections even with unlimited observations \cite{das2020systematic}. Spectral graph networks combine spatial and spectral message passing
\cite{stachenfeld2020graph}, while graph Fourier analysis on collective motion models was demonstrated in \cite{schultz2021analyzing}.

\section{A Bayesian Approach} \label{sec:our_approach}

We now describe our Bayesian approach; this includes a graph-based model and its extension to ``multi-hop'' filters, as well as a Bayesian inference paradigm using Bayesian continuous-discrete filtering and variational inference.

\subsection{Dynamical Process}
We stack particle positions and Brownian motions in $\V{X}(t), \V{B}(t) \in \mathbb{R}^{N \times d_x}$, with $\V{X}_{i,\cdot}(t) \triangleq \V{x}^{(i)}(t)^\top$ and $\V{B}_{i,\cdot}(t) \triangleq \V{B}^{(i)}(t)^\top$. The graph matrices $\V{S}$, $\V{W}$, and $\V{L}$ are $N \times N$.

We consider a graphical model with persistent (social) edges, modulated by a radial interaction kernel $\phi\bigl(\rcurs^{(i,j)}(t)\bigr)$. This results in a weighted graph, dependent on the current $\V{X}(t)$,
\begin{equation}
W_{ij}\bigl(\V{X}(t)\bigr)
=
\underbrace{S_{ij}}_{\text{persistent relationship}}
\underbrace{\phi\bigl(\rcurs^{(i,j)}(t)\bigr)}_{\text{interaction kernel}},
\end{equation}
where $\phi \colon \mathbb{R}^+ \to \mathbb{R}$ is a function called the \emph{interaction kernel}, which captures the magnitude and sign of interactions between two agents. The weighted graph $\V{W}$ defines a state-dependent graph Laplacian $\V{L}(\V{X})$ and is symmetric in the undirected case.

We then consider a diffusion equation depending on a polynomial graph filter $h\bigl(\V{L}(\V{X}(t))\bigr)$,
\begin{equation} \label{eq:our_model}
\mathrm{d}\V{X}(t) = h\bigl(\V{L}(\V{X}(t))\bigr)\V{X}(t) \, \mathrm{d}t + \mathrm{d}\V{B}(t) \, \V{\Sigma}^\top.
\end{equation}
Note that based on our stacking convention, the graph filters are left-multiplied with the state --- as they encode interactions between agents --- and the noise $\V\Sigma^\top$ is right-multiplied, as it encodes correlations within the states of a single agent.

We can compare this to the dynamical law  studied by Lang et al. \cite{lang2026a}, which is of the form
\begin{equation}
    \mathrm{d}\V{x}^{(i)}(t) = \sum_{j \neq i} S_{ij} \Phi\bigl(\brcurs^{(i,j)}(t)\bigr) \, \mathrm{d}t + \sigma \mathrm{d}\V{B}^{(i)}(t).
\end{equation}
For an interaction expressible as $\Phi\bigl(\brcurs^{(i,j)}(t)\bigr) \triangleq \phi\bigl(\rcurs^{(i,j)}(t)\bigr) \brcurs^{(i,j)}(t)$, our model is clearly a generalization, obtained with the graph filter $h(\lambda) = -\lambda$.

We can also compare this to the graph diffusion process, which is defined for a \emph{static} graph $\mathcal{G}$ that does not depend on the state $\V{X}(t)$ (as in the fixed-graph setting considered in \cite{pan2024}):
\begin{equation}
    \mathrm{d}\V{X}(t) = h(\V{L})\V{X}(t) \, \mathrm{d}t + \mathrm{d}\V{B}(t) \, \V{\Sigma}^\top.
\end{equation}
This is thus obtained when $\phi\bigl(\rcurs^{(i,j)}(t)\bigr) \equiv 1$. 

\subsection{Parameterization and Priors of the Dynamics}
The model in \cref{eq:our_model} is extremely broad, and it will be useful for us to consider specific parameterizations of the interaction kernel. For a Bayesian approach, we also place a prior on the persistent edges $S_{ij}$.

To place a prior on the persistent edges $S_{ij}$, we use a (symmetric) Dirichlet prior,
\begin{equation*}
    \V{S}_{i, \cdot} \sim \mathcal{D}(\alpha).
\end{equation*}
We choose $\alpha = 0.2$ throughout our experiments, which induces some level of sparsity among edges. For undirected graphs, we additionally impose the constraint $\V{S} = \V{S}^\top$.

For the interaction kernel $\phi$, we have considerable flexibility. For example, we are free to choose dictionary-based approaches (e.g., \cite{lang2026a}) or neural-network-based parameterizations. 
In this work, we use a parametric Gaussian process prior on $\phi$, known as a Hilbert space GP (HSGP) \cite{solin2020hilbert,riutort2023practical}. The HSGP approximates a Gaussian process with a spectral basis expansion; in particular, over a compact interval $[-L, L]$ and with $M$ basis functions, it places a prior
\begin{equation}
    \phi(\rcurs) = \sum_{j=1}^M \bigl(\rho(\sqrt{\mu_j})\bigr)^{1/2} \psi_j(\rcurs) \beta_j, \quad \beta_j \iid \mathcal{N}(0, 1),
\end{equation}
where $\rho(\cdot)$ is the power spectral density of the GP kernel, and
\begin{equation}
    \mu_j = \bigg(\frac{j\pi}{2L}\bigg)^2; \quad \psi_j(\rcurs) = L^{-1/2} \sin\bigl(\sqrt{\mu_j}(\rcurs+ L)\bigr).
\end{equation}
We use a Mat\'ern-3/2 kernel with lengthscale $\ell$ throughout.

\subsection{Observation Process}
We further assume noisy (Gaussian) observations,
\begin{equation}
    \V{y}^{(i)}(t_k) = \V{x}^{(i)}(t_k) + \V{\varepsilon}^{(i)}(t_k)
\end{equation}
where $\V{\varepsilon}^{(i)}(t_k)$ is i.i.d. Gaussian noise with covariance $\V{R} \in \mathbb{R}^{d_x \times d_x}$, and $t_1, \dots, t_T$ are some discrete time points of observations. We stack observations in $\V{Y}(t_k) \in \mathbb{R}^{N \times d_x}$, with $\V{Y}_{i,\cdot}(t_k) \triangleq \V{y}^{(i)}(t_k)^\top$, and write $\V{Y}_{1:T}$ for this sequence of matrices.

Notably, some previous work in this space considered only noiseless observations \cite{lu2022, miller2023a}. Additionally, missing observations are also pervasive in practice. The observation process above enables handling of missingness, without relying on intermediate data imputation methods for preprocessing. 

\subsection{Inference}

What we have now described is a continuous-discrete state-space model, with parameter vector $\V{\theta} = [\operatorname{vec}(\V{S})^\top, \V{h}^\top, \V{\theta}_\phi^\top, \operatorname{vec}(\V\Sigma)^\top, \operatorname{vec}(\V{R})^\top]^\top$ and a prior $p(\V{\theta}) = p(\V{S}) p(\V{h}) p(\V{\theta}_\phi)p(\V\Sigma,\V R)$. Here, $\operatorname{vec}$ stacks matrix columns, $\V{h} = [h_0, \dots, h_K]^\top$ contains the filter coefficients, and $\V{\theta}_\phi$ contains the interaction-kernel parameters, including the HSGP coefficients $\beta_1, \dots, \beta_M$. Our approach to infer $\V{\theta}$ is that of Bayesian system identification; this entails obtaining an (approximate) marginal likelihood $\tilde{p}(\V{Y}_{1:T} \given \V{\theta})$ from data, and obtaining an approximation to the posterior $\tilde{p}(\V{\theta} \given \V{Y}_{1:T}) \propto \tilde{p}(\V{Y}_{1:T} \given \V{\theta}) p(\V{\theta})$.

For the former, we use a continuous-discrete extended Kalman filter (CD-EKF) \cite{sarkka2019applied}. The CD-EKF is a practical approximate filtering algorithm, which works by locally linearizing the dynamics, and provides an approximate marginal likelihood $\tilde{p}(\V{Y}_{1:T} \given \V{\theta})$.

For the (approximate) Bayesian inversion, we use black-box stochastic variational inference (BB-SVI) \cite{ranganath2014black}; BB-SVI obtains an approximate posterior $q(\V{\theta})$ by stochastic optimization of the evidence lower bound (ELBO), with Monte Carlo estimates of its gradient. Formally, to specify BB-SVI, we must additionally specify a variational family. In all of our experiments, we use a multivariate Gaussian variational family in unconstrained parameter coordinates, with a diagonal-plus-low-rank covariance (using a rank-8 correction), as implemented in NumPyro \cite{phan2019composable}.

It is worth noting that the CD-EKF and BB-SVI are only two choices of a much broader family of potential tools. While we believe these choices are reasonable, part of our proposed viewpoint of learning interacting systems is that, within our framework, many existing tools are available. We leave the exploration of these alternatives to future work.

\subsection{Extensions of This Model}\label{sec:extensions}

Our GSP-based view of the model allows for several extensions. We discuss two here that we use in our experiments.

\textbf{Velocity-based interactions.} For agents that turn, interactions may act on velocity as well as position. To this end, we augment the positions $\V{X}$ with latent velocities $\V{V} \in \mathbb{R}^{N \times d_x}$, with $\V{V}_{i,\cdot} = (\V{v}^{(i)})^\top$, and use separate weighted graphs for position-based and velocity-based interactions:
\begin{equation}
    W^E_{ij}(\V{X})=S_{ij}\phi_E(\rcurs^{(i,j)}), \quad W^A_{ij}(\V{X})=S_{ij}g_A(\rcurs^{(i,j)}).
\end{equation}
Both graphs share the same persistent interaction coefficients $S_{ij}$ but use different functions: a signed function $\phi_E$ for position interactions, and a nonnegative $g_A$ for velocity-alignment interactions (cf. \cite{cucker2007emergent}). This nonnegative function may be parameterized via a GP composed with a softplus function. The resulting system is
\begin{equation}
\begin{aligned}
\mathrm{d}\V{X} &= \V{V}\,\mathrm{d}t,\\
\mathrm{d}\V{V} &= -\bigl[\V{L}_E(\V{X})\V{X}+\eta \V{P} \V{V}+H_A\bigl(\V{L}_A(\V{X})\bigr)\V{V}\bigr]\,\mathrm{d}t+\mathrm{d}\V{B}(t)\,\V{\Sigma}^\top,
\end{aligned}
\end{equation}
where $\V{P}=\V{I}-\V{1}\V{1}^{\top}/N$ removes the mean velocity.

\begin{figure*}[t]
  \centering
  \includegraphics[width=\linewidth]{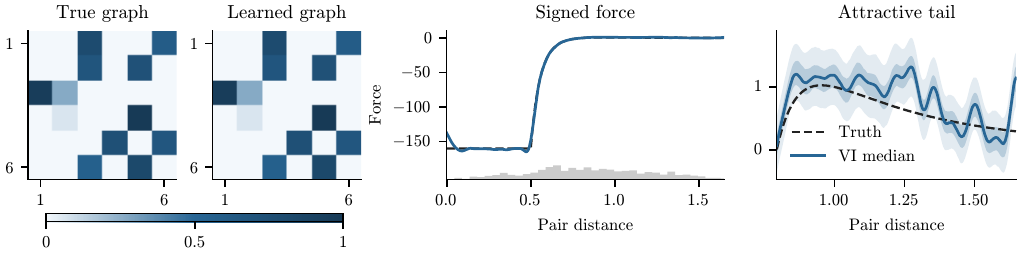}
  \caption{Directed weights (rows receive, columns send) and signed force with 128 HSGP modes. Blue: VI median and pointwise $50\%$ and $90\%$ intervals; dashed: truth. Gray: noisy training distances (separate scale).}
  \label{fig:exp-recovery}
\end{figure*}

\textbf{Directed interactions.} We may also allow for a \emph{directed graph}, dropping the symmetry requirement on $\V{W}$. This requires a new graph shift operator, as the standard graph Laplacian is no longer symmetric, and the graph Fourier transform used previously no longer applies; we thus use a generalized graph Laplacian~\cite{marques2020signal}. In particular, with $S_{ij}$ denoting influence from $j$ to $i$, we use $\V{L}_C(\V{X})=\operatorname{diag}\bigl(\V{W}^C(\V{X})\V{1}\bigr)-\V{W}^C(\V{X})$ for $C\in\{E,A\}$. Thus $(-\V{L}_A \V{V})_{i,\cdot}^\top=\sum_j W^A_{ij}(\V{v}^{(j)}-\V{v}^{(i)})$.

The one-hop alignment response is $H_A(\V{L})=\kappa\V{L}$, where $\V{L}=\V{L}_A(\V{X})$. We extend it to two hops with the quadratic polynomial $H_A(\V{L})=\kappa\V{L}+\gamma(2\V{L}-\delta\V{L}^2)$. Here $\delta>0$ is fixed and chosen so that $\V{Q}=\V{I}-\delta\V{L}$ is row-stochastic for a given configuration. Since $2\V{L}-\delta\V{L}^2=(\V{I}-\V{Q}^2)/\delta$, the added term compares each agent's velocity with its value after two rounds of neighbor averaging on the same graph.

\section{Experiments}\label{sec:experiments}

We illustrate the flexibility and effectiveness of our proposed methods and framework in experiments across synthetic and real data. First, we show graph and force recovery in an existing interacting system used in the experiments of \cite{lang2026a}. Second, we show in a real-world dataset tracking flocks of pigeons that two-hop responses may improve assimilation and prediction.

\subsection{Directed graph and force recovery}
We begin with a synthetic example that isolates the effectiveness of the HSGP force parameterization with the CD-EKF + BB-SVI inference combination. In particular, we use the directed graph Lennard--Jones system used in \cite{lang2026a}, in which six agents in $\mathbb{R}^2$ move according to the law
\begin{equation}
  \mathrm{d}\V{x}^{(i)}=\sum_{j\ne i}S_{ij}f\bigl(\rcurs^{(i,j)}\bigr)\frac{\brcurs^{(i,j)}}{\rcurs^{(i,j)}}\,\mathrm{d}t+10^{-3}\,\mathrm{d}\V{B}^{(i)},
\end{equation}
each with independent Brownian motion. For each receiver $i$, we choose two distinct senders uniformly from the other five agents. Their weights are drawn independently from $\mathcal{U}(0,1)$ and normalized so that $\sum_j S_{ij}^2=1$. This graph is fixed across paths. For inference in this experiment, each Dirichlet row draw is
subsequently normalized to unit Euclidean norm. The signed force magnitude is
\begin{equation}
  f(\rcurs)=
  \begin{cases}
    -160, & \rcurs<0.5,\\
    -\tfrac{1}{3}\rcurs^{-9}+\tfrac{4}{3}\rcurs^{-3}, & \rcurs\ge 0.5.
  \end{cases}
\end{equation}
It gives short-range repulsion and longer-range attraction, with a bounded repulsive core. Equivalently, the drift is $-\V{L}(\V{X})\V{X}$ with $W_{ij}(\V{X})=S_{ij}f\bigl(\rcurs^{(i,j)})\bigr/\rcurs^{(i,j)}$ for nonzero distances. 

In this experiment, we place the HSGP prior on $f$, with $\phi(\rcurs)=f(\rcurs)/\rcurs$ for $\rcurs>0$. For the GP hyperparameters, we use priors of \(\log a\sim\mathcal N(\log 100,1^2)\) and \(\log\ell\sim\mathcal N(\log 0.2,0.5^2)\), where \(a\) is the GP amplitude. We use 32 training paths and 100 test paths, all observed at 51 times spaced $10^{-4}$ apart, from $t=0$ to $t=0.005$. The diffusion coefficient and measurement-noise standard deviation are fixed at $10^{-3}$. 

To initialize the VI, we adapt a version of alternating least squares (similar to \cite{lang2026a}), alternating between the persistent graph weights and HSGP coefficients. We then fit a 128-mode HSGP for 150 VI updates with Adam at learning rate $0.003$. Relative graph (Frobenius), force (weighted by test pair distances), and held-out drift errors are $0.32\%$, $1.61\%$, and $1.41\%$, respectively. We visualize the recovered graph, force, and a close-up on its ``attractive tail'' in \cref{fig:exp-recovery}.

\begin{figure}[t]
  \centering
  \includegraphics[width=\linewidth]{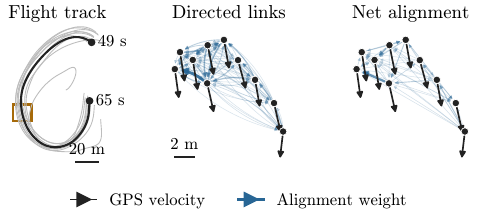}
  \caption{Learned velocity alignment during ff11 training. (Left) The flight path of the birds from 49~s to 65~s. (Center) All 90 directed links at a snapshot of time highlighted by the orange box; $j\to i$ denotes influence from $v^j$ to $v^i$, weighted by the posterior median of $W^A_{ij}(X(t))$. (Right) Net alignment: arrows point in the direction of the larger reciprocal weight, using the posterior median of their difference. Black arrows show velocities estimated via finite differences. }
  \label{fig:exp-graph}
\end{figure}

\subsection{Tracking Flocks of Pigeons}
The synthetic dataset results illustrate the effectiveness of a GP parameterization and CD-EKF + BB-SVI for joint network-interaction learning in a controlled environment. Our proposed inference methodology additionally provides considerable flexibility for expressive models, and our GSP framing suggests a ``two-hop'' extension of the typical model. We now show both empirically on a real-world dataset, tracking flocks of pigeons in $\mathbb{R}^3$ with GPS \cite{nagy2010hierarchical}.

From the dataset of Nagy et al., we use 10 flights (ff2--ff11); we select a time window of approximately 300--500 s in which the birds are in flight, and remove birds that are not flocking (either remaining stationary, or flying separately from the flock). We omit ff1, for which no suitable window exists. Each window was then split into 50\% training data and 50\% test data.

For $\V{S}$, we normalize rows such that \(\sum_{i\ne j}S_{ij}=N\). Each kernel is parameterized by a 64-mode HSGP with independent priors \(\log\ell_E,\log\ell_A\sim\mathcal N(0,0.5^2)\), with \(\log a_E\sim\mathcal N(\log 0.01,1^2)\) and \(\log a_A\sim\mathcal N(\log 0.75,0.5^2)\). The log rates \((\log\eta,\log\kappa,\log\gamma)\) are independently and normally distributed, with unit variance and means \((-3,-2.5,-3)\). The process diffusion term $\V{\Sigma}$ comprises a scale for individual and centroid accelerations, each  \(\operatorname{HalfNormal}(0.3)\)-distributed, and the GPS measurement standard deviation is \(\operatorname{HalfNormal}(0.1)\)-distributed.

The one-hop and two-hop models were trained using observations at 1~Hz, for 400 BB-SVI updates, with each BB-SVI update using a window of 60 observations. Nagy et al. consider an interpolation of locations for some missing observations; we exclude interpolated values in training, and include them in scoring if and only if the period of interpolation is at most 1~s. An example of a trained graph is shown in \cref{fig:exp-graph}.

To test the effectiveness of each model in assimilating data and predicting behavior, we use observations of a ``leader'' only, and predict the rest of the flocking birds. To select a leader, we adapt the heading-based method of Nagy et al.~\cite{nagy2010hierarchical} to select a pigeon that tends to change heading earlier than the other pigeons. 

To score predictions, we consider the continuous ranked probability score (CRPS), which measures both accuracy and calibration of a probabilistic estimate. 
For a scalar distribution $F$ and true value $y$, the CRPS is defined as
\begin{equation}
  \operatorname{CRPS}(F,y)=\mathbb{E}|Z-y|-\tfrac{1}{2}\mathbb{E}|Z-Z'|,
  \quad Z,Z'\overset{\mathrm{iid}}{\sim}F.
\end{equation}
We can then estimate the CRPS via Monte Carlo samples, using 1024 predictive samples at each timestep. These predictive samples comprise 32 joint predictions at each timestep, each using 32 samples of the time-invariant parameters. We consider the mean CRPS of coordinates for all followers, and for the ``spread'' of the flock, defined as the root-mean-square distance from the centroid of the flock. 

\begin{figure}[t]
  \centering
  \includegraphics[width=\linewidth]{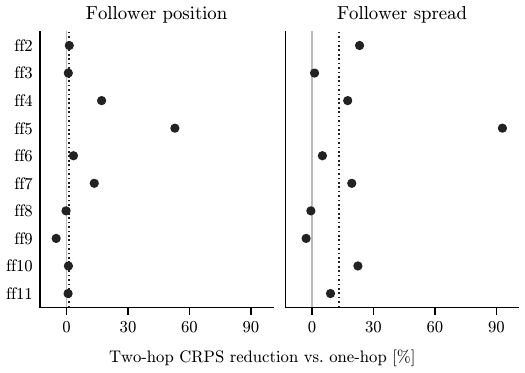}
  \caption{Held-out CRPS reduction with two hops relative to one hop (positive is better). Each dot is a flight; dotted lines mark the across-flight medians.}
  \label{fig:exp-tracking}
\end{figure}

We show median percent improvement in CRPS to follower position and spread in \cref{fig:exp-tracking}. The two-hop model beats the one-hop model in 8/10 flights in both CRPS metrics, with a median reduction of 1.1\% and 13.2\% for follower coordinates and follower spread, respectively. 

Both models consistently beat the deterministic baseline, where the flock is translated with respect to the leader in terms of follower coordinate CRPS. In terms of spread CRPS, the one-hop model beats this baseline in 7/10 flights, and the two-hop model beats it in 8/10 flights. 

\section{Discussion \& Conclusions} \label{sec:conclusions}

In this work, we introduced a paradigm for modeling and learning of interacting systems grounded in Bayesian and graph signal processing. This viewpoint values practical algorithms and parameterizations, while retaining  potential downstream interpretability; the framework is moreover quite general, with many plug-and-play choices available across models, parameterizations, and inference methods. Our experiments serve as a feasibility study, showing that reasonable off-the-shelf choices can perform well. This suggests considerable future work, both theoretical (when do these practical algorithms provide guarantees?) and empirical (the CD-EKF and BB-SVI are likely suboptimal; how can we improve upon them?) in nature.

The GSP lens employed here also appears fruitful: we can model interactions as a graph filter, which in some way interpolates between the typical SDEs used in IPS and the graph diffusion process. We showed in a real-world dataset that this ``two-hop'' family of models may be beneficial. But this experiment remains limited, and further investigation is warranted. An exciting question for future work is: what can we learn about animal interactions from these higher-order interaction terms? Do they have convincing biological explanations? And can we use graph-based explanations to infer properties about behavior (\'a la \cite{schultz2021analyzing})?

We view our graph-based, Bayesian SP perspective on interacting particle systems as a practical, method-rich framework in which to design, learn, and analyze interacting systems. We are optimistic that this view can lead to further advances --- in the theory and in the practice --- of analyzing the collective behavior of animals.

\section*{AI Use Declaration}
We used generative AI to assist in implementation, experiment, and plotting code (OpenAI models via Codex), as well as to assist in editing the manuscript (ChatGPT 6 Pro). 

\bibliographystyle{IEEEtran}
\bibliography{main}

\end{document}